\documentclass[prd,aps,nofootinbib,11pt]{revtex4-2}
\usepackage{amsmath,amssymb}
\usepackage{slashed}
\usepackage{multirow}
\usepackage{array,booktabs}
\usepackage{graphicx}
\usepackage{epstopdf}
\usepackage{hyperref}
\hypersetup{colorlinks=true, linkcolor=blue, citecolor=blue, urlcolor=blue}

\newcommand{\arxivlink}[2]{\href{https://arxiv.org/abs/#1}{[arXiv:#1 [#2]]}}

\begin{document}

\title{Electromagnetic radiative decays of the spin-orbit mixed \(B_c(1P)\) and \(B_c(2P)\) states: extracting the \(^1P_1\)-\(^3P_1\) mixing angle}
	
\author{Yi-Yi Rui$^{1,2,3}$,
Qiang Li$^4$,
Tianhong Wang$^5$,
Zhi-Hui Wang$^{6,7}$,
Su-yan Pei$^8$,
Guo-Li Wang$^{1,2,3}$\footnote{corresponding author}}
\affiliation{$^1$ Department of Physics, Hebei University, Baoding 071002, China\\
$^2$ Hebei Key Laboratory of High-Precision Computation and Application of Quantum Field Theory, Baoding 071002, China\\
$^3$ Hebei Research Center of the Basic Discipline for Computational Physics, Baoding 071002, China\\
$^4$ School of Physical Science and Technology, Northwestern Polytechnical University, Xi'an 710072, China\\
$^5$ School of Physics, Harbin Institute of Technology, Harbin 150001, China\\
$^6$ Key Laboratory of Physics and Photoelectric Information Functional Materials, North Minzu University, Yinchuan 750021, China\\
$^7$ School of Electrical and Information Engineering, North Minzu University, Yinchuan 750021, China\\
$^8$ Department of Basic Industrial Education, Hebei Vocational University of Industry and Technology,
Shijiazhuang, China
}

\begin{abstract}
The LHCb Collaboration has recently reported the first observation of a broad \(B_c(1P)\) structure in the \(B_c^+\gamma\) mass spectrum, while the individual \(1P\) states and the \(^1P_1\)-\(^3P_1\) mixing angle remain unresolved. We calculate the electromagnetic radiative decays of the spin-orbit mixed \(B_c(1P_1,1P_1')\) and \(B_c(2P_1,2P_1')\) states into \(B_c^{(*)}\gamma\) using the instantaneous Bethe-Salpeter equation, including the leading E1 transition and the higher-order M2, E3, and M4 multipoles. We also propose a method to extract the mixing angle from the E1-isolated width ratios. The \(1P\) states show a characteristic complementary pattern: \(B_c(1P_1)\) decays preferentially to \(B_c^*\gamma\), while \(B_c(1P_1')\) decays preferentially to \(B_c\gamma\). The \(2P\) states, which have not yet been observed, exhibit a more complex pattern because of the node structure and the mixing angle. The E1 contribution dominates, but relativistic corrections and partial-wave interference are non-negligible. Isolating the E1 contribution yields mixing angles closer to the model values. These results provide guidance for future experimental searches.
\end{abstract}
		
	\maketitle

\section{Introduction}

Doubly heavy mesons, bound states of two heavy quarks, offer a clean platform for studying the dynamics of heavy-quark bound states, since they contain no light valence quarks and are therefore free from the complications associated with light-quark degrees of freedom. The singly charged \(B_c^+\) meson, composed of a \(c\) quark and a \(\bar b\) antiquark, is particularly special: it is the only doubly heavy meson system whose two heavy quarks have different flavors. The \(B_c\) meson was first observed by the CDF Collaboration at the Tevatron \(p\bar p\) collider in 1998 through its semileptonic weak decay \cite{BcCDF1998}, and its hadronic weak decay modes were subsequently confirmed \cite{CDF:2005yjh,CDF:2007umr,D02008}. The LHCb experiment has since observed \(B_c\) in a wide range of decay channels \cite{LHCb2012a,LHCb2013a,LHCb2013b,LHCb2013e}. These measurements have stimulated extensive experimental and theoretical interest in the \(B_c\) system \cite{Chang2002,Colangelo2000,Qiao2014,Ivanov2006,Kiselev1993,Chang1994,Liu1997,Kiselev2000}.

In recent years, the study of \(B_c\) spectroscopy has entered a new stage. In 2014, the ATLAS Collaboration observed the pseudoscalar \(B_c(2S)\) meson \cite{ATLAS:2014lga}; in 2019, the vector \(B_c^*(2S)\) meson was observed by the CMS Collaboration \cite{CMS:2019uhm} and LHCb Collaboration \cite{bcweak}; and very recently, the vector \(B_c^*(1S)\) meson was directly observed by ATLAS \cite{ATLAS:2026ubk}. With these observations, all four low-lying $S$-wave states have now been established. As for the $P$-wave states, in 2025 the LHCb Collaboration reported the first observation of orbitally excited \(B_c\) states \cite{LHCb2025,observe1p2025}: a broad peaking structure in the \(B_c^+\gamma\) mass spectrum with a significance exceeding \(7\sigma\), compatible with the lowest $P$-wave \(B_c^+\) states predicted by lattice QCD and various QCD models \cite{Davies:1996gi,Gupta:1995ps,Fulcher:1998ka,Ebert2002,Godfrey2004,Liqi2019,Li:2023wgq}. The structure is broader than a single peak, indicating multiple overlapping states, and is well described by a two-peak effective model. According to theoretical expectations, two of the peaks arise from direct \(1P_1,1P_1'\to B_c\gamma\) transitions, while the other four arise from \(1P_0,1P_1,1P_1',1P_2\to B_c^*\gamma\), where the soft photon from \(B_c^*\to B_c\gamma\) is not detected; consequently, six overlapping peaks are expected in the \(B_c\gamma\) mass spectrum. The present data cannot yet resolve the individual states or determine the mixing angle between the \(^1P_1\) and \(^3P_1\) components.

Because the \(b\) and \(c\) quarks have different flavors, the \(B_c\) meson exhibits distinctive decay properties. The \(B_c(1S)\) ground state decays only through weak interactions and thus provides an ideal platform for weak-interaction studies \cite{Chang1994,Kiselev2000,Ivanov2006}. The dominant decay channel of \(B_c^*(1S)\) is electromagnetic radiative decay \cite{Fulcher:1998ka,Ebert2002,Ke:2010vx,Chen:2016spr}. Although \(B_c(2S)\) and \(B_c^*(2S)\) cannot annihilate into gluons through the strong interaction to produce light mesons, their dominant decay modes are still strong decays: \(B_c^{(*)}(2S)\to B_c^{(*)}\pi^+\pi^-\) \cite{Godfrey2004,Li:2023wgq,bc2s}, radiative decays are also sizable \cite{Ebert2002,Godfrey2004,Devlani2014,Wang:2015yea}, but weak decays are very small \cite{Wang:2025xev}. Like \(B_c(2S)\), the \(1P\) multiplet also lies below the \(BD\) threshold, so strong decays into a pair of heavy mesons are kinematically forbidden. Their remaining hadronic transitions, such as pion emission, are expected to be relatively weak. Electromagnetic radiative transitions \cite{Gershtein:1994dxw,Ebert2002,Godfrey2004} are therefore expected to dominate the total widths of the \(1P\) states. The radially excited \(2P\) multiplet straddles the \(BD\) threshold, so strong decays may become kinematically allowed and may dominate the total widths; the radiative channels are therefore not necessarily dominant. Nevertheless, the radiative decays of the \(2P\) states remain an important probe of their wave functions and of the mixing mechanism. Since the \(2P\) states have not yet been observed, theoretical predictions for their radiative widths are particularly valuable for future experimental searches.

The lowest orbital $P$-wave excitations contain four states: \(1^3P_0\), \(1^3P_1\), \(1^3P_2\), and \(1^1P_1\). Because the \(b\) and \(c\) quarks have different masses and flavors, charge conjugation is not a good symmetry. Therefore, the \(^1P_1\) and \(^3P_1\) states are not mass eigenstates,  i.e.\ they are not physical states. The physical states are their admixtures, 
namely \(1P_1\) and \(1P_1'\). The E1 selection rules are particularly clear: in the E1 limit, a pure \(^3P_1\) state can decay only to \(B_c^*\gamma\), while a pure \(^1P_1\) state can decay only to \(B_c\gamma\). Since the physical states are mixtures, both channels are open, and the partial widths are controlled by the mixing angle. Radiative decays therefore provide an ideal probe for directly extracting the mixing angle and the meson wave function.

In the \(S\)-\(L\) coupling scheme, one directly solves for the \(n^1P_1\) and \(n^3P_1\) states, whereas the physical states correspond to the \(nP_1\) and \(nP_1'\) states obtained in the \(j\)-\(j\) coupling scheme;
the \(S\)-\(L\) coupled states can be transformed into the \(j\)-\(j\) states through a linear mixing transformation \cite{Rosner:1985dx,Godfrey:1986wj}, and vice versa.
The mixing angle depends on the interaction potential and, more specifically, is directly related to its spin-orbit coupling term \cite{Rosner:1985dx,Godfrey:1986wj}. Since different potential models employ different interaction potentials, they yield rather different mixing angles. For example, Ref.~\cite{LHCb2025} lists values with magnitudes between about \(17^\circ\) and \(55^\circ\). In general, the interaction potential is obtained by a nonrelativistic expansion of the quark spinors for single-gluon exchange; truncating the expansion at different orders gives different potentials and hence different mixing angles. In contrast, we adopt a completely different approach and calculate the mixing angle from relativistic wave functions \cite{liq1+}. The relativistic \(J^P=1^+\) wave function is obtained by solving the instantaneous Bethe-Salpeter (Salpeter) equation without 
employing a nonrelativistic expansion \cite{WangWu1-}; therefore, relatively accurate mixing angles can be obtained. In a previous work, we obtained the mass spectrum and wave functions of the \(B_c\) system in the same framework \cite{bcmass}, including the corresponding mixing angles. Building on this, we calculate the E1 radiative decays of the \(1P\) states.

In this paper, we use the instantaneous Bethe-Salpeter equation \cite{BetheSalpeter1951,Salpeter1952} to study the E1 radiative decays of the \(1^+\) P-wave states \(B_c(1P_1)\) and \(B_c(1P_1')\), and their radially excited partners \(B_c(2P_1)\) and \(B_c(2P_1')\). Since we construct the wave functions according to the \(J^P\) of the particle rather than using the nonrelativistic \({}^{2S+1}L_J\) basis, the \(1^+\) wave function contains not only a nonrelativistic $P$-wave component but also a relativistic $D$-wave component \cite{bcmass}. Similarly, the \(0^-\) wave function contains not only a nonrelativistic $S$-wave component but also a relativistic $P$-wave component  \cite{bcmass}. Therefore, we study the relativistic effects in the decay processes. We focus on how the mixing angle affects the radiative decay widths of the \(1P_1\) and \(1P_1'\) states into the pseudoscalar \(B_c\) and vector \(B_c^*\) channels, and compare our results with other theoretical predictions. Our results are expected to provide guidance for future experiments aimed at separating the \(1P_1\) and \(1P_1'\) states and searching for the \(2P\) states.

The remainder of this paper is organized as follows. In Sec.~\ref{sec:theory}, we describe our theoretical framework, including the expression for the hadronic transition amplitude, the relativistic wave functions of the initial- and final-state mesons, and the form factors. Section~\ref{sec:results} presents our results for the radiative decay widths, together with the contributions from individual partial waves. We summarize this paper in Sec.~\ref{sec:summary}.

\section{Theoretical framework}
\label{sec:theory}
\subsection{Transition amplitude}
The $S$-matrix element for the radiative electromagnetic decay 
$B_c(1P_1,1P_1')\to B_c^*\gamma$, and analogously for $B_c(1P_1,1P_1')\to B_c\gamma$, is of the form
\begin{equation}
	\begin{aligned}
\langle P_f,\epsilon_f;k,\epsilon_\gamma|S|P,\epsilon\rangle
=(2\pi)^4 \delta^4(P_f + k - P)\epsilon_\gamma^\xi \mathcal{M}_\xi,
\end{aligned}
\end{equation}
where $\epsilon$, $\epsilon_\gamma$, and $\epsilon_f$ denote the polarisation vectors of the initial axial-vector 
state $B_c(1P_1,1P_1')$, the emitted photon, and the final vector meson $B_c^*$, respectively; 
$P$, $k$, and $P_f$ are the corresponding momenta; and $\mathcal{M}$ stands for the 
$B_c(1P_1,1P_1')\to B_c^*$ transition amplitude.

\begin{figure}[htbp]
	\centering
	\includegraphics[width=0.85\textwidth]{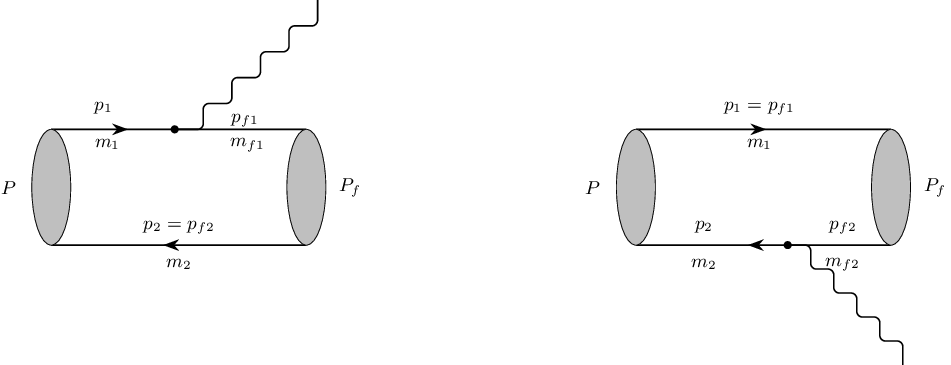}
	\caption{Feynman diagrams for Radiative decays. }
	\label{fig:feyn_rad}
\end{figure}

This radiative transition receives contributions from two Feynman diagrams, shown in Fig.~\ref{fig:feyn_rad}. The photon can be emitted either from the charm quark or from the anti-bottom quark. In our approach, we solve the Salpeter equation \cite{Salpeter1952}, i.e.\ the Bethe-Salpeter equation \cite{BetheSalpeter1951} under the instantaneous approximation. A key advantage of this formalism is that, despite the instantaneous approximation, the wave functions retain the dominant relativistic corrections. While relativistic effects in doubly heavy mesons are commonly assumed to be small, our earlier work revealed that for excited states, particularly highly excited ones, these corrections are in fact sizable \cite{Geng:2018qrl,Wang:2020zbr}. A relativistic treatment is thus more appropriate. Within the Mandelstam formalism  \cite{Mandelstam1955}, the transition amplitude is cast as an overlap integral over the initial- and final-state meson wave functions,
\begin{equation}
	\begin{aligned}
		\mathcal{M}_\xi = \int\frac{d^3q_{_\perp}}{(2\pi)^3}
		\mathrm{Tr}\Bigg[Q_1
		\frac{\slashed{P}}{M}\overline{\varphi_{P_f}^{++}}(q_{_\perp}+\alpha_2 P_{f\perp})
		\gamma_\xi \varphi_P^{++}(q_{_\perp}) -Q_2 \overline{\varphi_{P_f}^{++}}(q_{_\perp}-\alpha_1 P_{f\perp})
		\frac{\slashed{P}}{M}\varphi_P^{++}(q_{_\perp})\gamma_\xi
		\Bigg],
	\end{aligned}
	\label{eq:m}
\end{equation}
in the above, $\varphi_P^{++}$ denotes the positive-energy wave function, while the final-state counterpart is $\bar{\varphi}_{P_f}^{++} = \gamma^{0} (\varphi_{P_f}^{++})^\dagger \gamma^{0}$; $Q_1,~Q_2$ is the electric charge carried by the quark or antiquark. The quantity $q$ represents the relative momentum between the constituent quark and antiquark within the meson. Its relation to the meson momentum $P$ and the individual quark momenta $p_1$ and $p_2$ is given by
$$
p_i=\alpha_{i}P+(-1)^{i+1}q,\quad \alpha_{i}=\frac{m_i}{m_1+m_2}, \quad i=1~(\text{quark}),\quad 2~ (\text{antiquark}),
$$
where $m_1$, $m_2$ are the corresponding quark masses. In Eq. (\ref{eq:m}), we have introduced the transverse projections 
$$q_{_\perp} = q - \frac{P\cdot q}{M^2} P,~~~P_{f\perp} = P_f - \frac{P\cdot P_f}{M^2} P.$$ In the initial-meson rest frame, where $P=(M,\mathbf{0})$, these reduce to the familiar three-vectors $q_{\perp}=(0,\vec{q}\,)$ and $P_{f\perp}=(0,\vec{P}_f)$.

\subsection{Relativistic wave functions}\label{sec:rel}
\subsubsection{$1^{+}$ Wave Function and Mixing Angle}
In the instantaneous approximation, the relative momentum reduces to $q = q_{\perp}$, and the general form of the relativistic wave function for a $1^{+}$ meson can be written as \cite{liq1+}
\begin{equation}
\begin{aligned}
\varphi^{1^+}_{_P}(q_{_{\perp}})
&= \epsilon\cdot q_{_\perp}
\left(
f_1 + f_2\frac{\slashed{P}}{M}
+ f_3\frac{\slashed{q}_\perp}{M}
+ f_4\frac{\slashed{P}\slashed{q}_\perp}{M^2}
\right)\gamma^5 \\
&\quad + \frac{i\varepsilon_{\mu\nu\rho\sigma}\gamma^\mu P^\nu q_\perp^\rho \epsilon^\sigma}{M}
\left(
g_1 + g_2\frac{\slashed{P}}{M}
+ g_3\frac{\slashed{q}_\perp}{M}
+ g_4\frac{\slashed{P}\slashed{q}_\perp}{M^2}
\right),
\end{aligned}
\label{eq:1+}
\end{equation}
where $P$ and $M$ denote the four-momentum and mass of the axial-vector meson, and $\epsilon$ is its polarization vector. $\varepsilon_{\mu\nu\rho\sigma}$ is the Levi-Civita symbol. The components $f_i$ and $g_i$ ($i=1,2,3,4$) are radial wave functions to be determined and are functions of \(-{q}^2_\perp=\vec{q}^{\,2}\). Substituting this wave-function representation into the complete Salpeter equation and solving it, we obtain the mass spectrum and the numerical solutions for the radial wave functions \cite{liq1+,bcmass}.

In the $S$--$L$ coupling scheme, the $^1P_1$ and $^3P_1$ states are two independent and 
distinguishable states. In that case, the first four terms of the wave function in 
Eq.~(\ref{eq:1+}), those containing the radial functions $f_i$, represent the wave function 
of the $^1P_1$ meson \cite{Wang:2007av}, whose quantum numbers are $J^{P(C)}=1^{+(-)}$, where the charge-conjugation 
parity $C$ is a good quantum number only for equal-mass systems. The last four terms, those 
containing $g_i$, represent the wave function of the $^3P_1$ meson \cite{Wang:2007av}, with 
$J^{P(C)}=1^{+(+)}$. It is therefore evident that the wave function of Eq.~(\ref{eq:1+}) 
corresponds to a mixed state of $^1P_1$ and $^3P_1$.

Traditionally, the  wave functions of $^1P_1$ and $^3P_1$ are solved separately and then mixed as follows to obtain the wave functions of the physical states \(1P_1\) and \(1P_1'\) (shortly $1P$ and $1P'$) \cite{Godfrey2004},
\begin{equation}\label{mix1}
\begin{cases}
	|1P_1\rangle = \cos\theta\,|1^{3}P_{1}\rangle - \sin\theta\,|1^{1}P_{1}\rangle, \\
	|1P_1'\rangle = \sin\theta\,|1^{3}P_{1}\rangle + \cos\theta\,|1^{1}P_{1}\rangle,
\end{cases}
\end{equation}
where $\theta$ is the mixing angle, whose value is fixed by the spin-orbit terms in the 
interaction potential \cite{Godfrey2004}.

In contrast, we adopt a completely different approach. The wave function in Eq.~(\ref{eq:1+}) itself contains an admixture of \(^1P_1\) and \(^3P_1\), and the values of the radial wave functions (and hence the mixing angle) are determined by the relativistic dynamical equation, the Salpeter equation. Substituting the wave function of Eq.~(\ref{eq:1+}) into the complete Salpeter equation, the solutions exhibit the following features \cite{liq1+,bcmass}: there are four independent radial wave functions rather than eight, and we choose \(f_1,f_2,g_1,g_2\) as the independent radial wave functions. The first two solutions have close masses, and none of their radial wave functions has a node; that is, the first two solutions correspond to the \(1P\) states, namely \(1P\) and \(1P'\). The third and fourth solutions also have close masses, and each has one node in its radial wave functions, corresponding to the \(2P\) and \(2P'\) states, and so on.

The $1^+$ wave function obeys the 
normalisation condition
\begin{equation}
	\int \frac{d\vec{q}}{(2\pi)^3} \frac{8\omega_1\omega_2 \vec{q}^2}{3M(m_1\omega_2+m_2\omega_1)}
	\big(f_1f_2 - 2g_1g_2\big)= 1
	\equiv \cos^2\theta+\sin^2\theta,
	\label{eq:norm}	
\end{equation}
where  $\omega_1$ and $\omega_2$ are the energies of quark and antiquark.
We note that the \(^1P_1\) wave function (with \(f_1,f_2\)) and the \(^3P_1\) wave function (with \(g_1,g_2\)) have no cross terms in the normalization condition. This allows us to define the mixing angle  \cite{liq1+,bcmass} as shown in the second equality of the normalization formula, Eq.~(\ref{eq:norm}). Of course, this formula alone would give multiple solutions for the mixing angle. However, by comparing with the wave functions obtained by solving the \(^1P_1\) and \(^3P_1\) states separately  \cite{Wang:2007av} and with the conventional mixing formula, Eq.~(\ref{mix1}), we obtain a uniquely determined mixing angle of the form defined in Eq.~(\ref{mix1}).

The transition amplitude in Eq.~(\ref{eq:m}) involves the positive-energy wave function of the meson, rather than the full Salpeter wave function. From the Salpeter equation, the positive-energy wave function for the $1^+$ meson is obtained as
\begin{equation}
\begin{aligned}
\varphi_{P}^{++}(q_{_{\perp}})
&= \epsilon\cdot q_{_\perp}
\left(
F_1 + F_2\slashed{P}
+ F_3\slashed{q}_\perp
+ F_4\slashed{P}\slashed{q}_\perp
\right)\gamma^5 \\
&\quad + i\varepsilon_{\mu\nu\rho\sigma}\gamma^\mu P^\nu q_\perp^\rho \epsilon^\sigma
\left(
G_1 + G_2\slashed{P}
+ G_3\slashed{q}_\perp
+ G_4\slashed{P}\slashed{q}_\perp
\right),
\end{aligned}
\label{eq:1+++}
\end{equation}
where the coefficients $F_i$ and $G_i$ ($i=1,2,3,4$) are functionals of the radial wave functions $f_i$ and $g_i$; their explicit expressions are collected in Appendix A. We note that for heavy mesons, and doubly heavy ones in particular, the inequality $(M-\omega_1-\omega_2)\ll (M+\omega_1+\omega_2)$ implies that the positive-energy wave function coincides with the full wave function to an excellent approximation.

In conventional approaches, the wave function is taken to be a pure \(L\)-wave, because it is constructed according to the nonrelativistic \(^{2S+1}L_J\) classification and therefore contains only the \(L\)-wave. In our approach, we start from the premise that \(J^P\) is a good quantum number and construct the relativistic wave function accordingly. In the relativistic case, \(L\) is no longer a good quantum number, so the wave function contains not only the nonrelativistic \(L\)-wave but also other partial waves that contribute relativistic corrections. For example, in Eq.~(\ref{eq:1+++}), the terms with coefficients \(F_1,F_2,G_1,G_2\) are $P$-wave terms and give the nonrelativistic contribution. The terms with \(F_3,F_4,G_3,G_4\), by contrast, are $D$-wave rather than $P$-wave terms  \cite{liq1+,bcmass}; they appear only in the relativistic treatment and provide the relativistic corrections.

\subsubsection{$0^-$ wave function}
The relativistic wave function of a pseudoscalar meson with \(J^P=0^-\) can be written as
\cite{Kim0-}
\begin{equation}
\varphi^{0^-}_{P_f}(q_{_{f\perp}})=\bigl( c_1 \slashed{P}_{f}+ c_2 M_{f}+ c_3 \slashed{q}_{f\perp}+ c_4\frac{\slashed{P}_{f} \slashed{q}_{f\perp}}{M_{f}}\bigr)\gamma_5,
\label{eq:0-}
\end{equation}
where \(P_f\) and \(M_f\) are the four-momentum and mass of the meson, respectively, and \(q_{_{f\perp}}\) is the instantaneous relative momentum. The radial wave functions to be determined, \(c_i\) (\(i=1,2,3,4\)), are functions of \(-{q}^2_{_{f\perp}}\). The positive-energy part of this wave function is
\begin{equation}
\varphi_{P_f}^{++}(q_{_{f\perp}})=\bigl(C_1\slashed{P}_{f} +C_2 M_{f} +C_3\slashed{q}_{f\perp} +C_4\frac{\slashed{q}_{f\perp} \slashed{P}_{f}}{M_{f}}\bigr)\gamma_5.
\label{eq:0-++}
\end{equation}
The coefficients \(C_i\) (\(i=1,2,3,4\)) are functions of the radial wave functions \(c_i\), the quark masses, and the quark energies; their explicit expressions are given in Appendix A. As with the \(1^+\) wave function, the wave function of this pseudoscalar meson is not a pure partial wave. The terms with coefficients \(C_1\) and \(C_2\) are $S$-wave terms and constitute the nonrelativistic contribution; the terms with coefficients \(C_3\) and \(C_4\) are $P$-wave terms and constitute the relativistic corrections.

\subsubsection{$1^-$ wave function}
The general relativistic wave function for a $1^{-}$ vector meson in the instantaneous approach can be written as \cite{Wang1-,WangWu1-}
\begin{equation}
\begin{aligned}
\varphi^{1^{-}}_{P_f}(q_{_{f\perp}})
&= (q_{_{f\perp}}\cdot \epsilon_{_f})\left[d_1+\frac{\slashed{P}_{f}}{M_{f}}d_2
+\frac{\slashed{q}_{f\perp}}{M_{f}}d_3+\frac{\slashed{P}_{f}\slashed{q}_{f\perp}}{M_{f}^2}d_4\right] + M_{f}\slashed{\epsilon}_{f}\left[d_5+\frac{\slashed{P}_{f}}{M_{f}}d_6\right] \\
&\quad +\left(\slashed{q}_{f\perp}\slashed{\epsilon}_{f} - q_{_{f\perp}}\cdot\epsilon_{_f}\right)d_7 
 + \frac{1}{M_{f}}\left[\slashed{P}_{f}\,\slashed{\epsilon}_{f}\, \slashed{q}_{f\perp}-\slashed{P}_{f}(q_{_{f\perp}}\cdot\epsilon_{_f})\right]d_8,
\end{aligned}
\label{eq:1-}
\end{equation}
where $\epsilon_{_f}$ is the polarization vector of the vector meson.
There are eight radial wave functions $d_i\equiv d_i(-q^2_{_{f\perp}})$ ($i=1,2,...,8$), according to the Salpeter equation, only four are independent, and we choose $d_{3}$, $d_{4}$, $d_{5}$ and $d_{6}$ as the independent radial wave functions. 

The corresponding positive-energy wave function is written as
\begin{equation}
\begin{aligned}
\varphi_{P_f}^{++}(q_{_{f\perp}})
&= q_{_{f\perp}}\cdot \epsilon_{_f}\left[D_1 + D_2\frac{\slashed{P}_{f}}{M_{f}}
+ D_3\frac{\slashed{q}_{f\perp}}{M_{f}} + D_4\frac{\slashed{P}_{f}\slashed{q}_{f\perp}}{M_{f}^2}\right] \\
&\quad + M_{f}\slashed{\epsilon}_{f}\left[D_5 + D_6\frac{\slashed{P}_{f}}{M_{f}}
+ D_7\frac{\slashed{q}_{f\perp}}{M_{f}} + D_8\frac{\slashed{P}_{f}\slashed{q}_{f\perp}}{M_{f}^2}\right],
\end{aligned}
\label{eq:1-++}
\end{equation}
and the expressions of the coefficients $D_{i}(i=1,2,...,8)$ are shown in the appendix A.

The partial-wave structure of the vector-meson wave function constructed with \(J^P=1^-\) is relatively complex and contains three partial-wave components. Traditionally, a vector meson is described by a nonrelativistic wave function and labeled as a \(^3S_1\) state, for which the wave function is a pure $S$-wave. In our approach, however, the wave function contains $S$-, $P$-, and $D$-wave components. The terms with \(D_5\) and \(D_6\) are the $S$-wave terms; they provide the nonrelativistic contribution and correspond to the $S$-wave in the \(^3S_1\) description. The terms with \(D_1\), \(D_2\), \(D_7\), and \(D_8\) are $P$-wave terms and provide the dominant relativistic corrections, while the \(D_3\) and \(D_4\) terms contain both $S$- and $D$-wave components and contribute only small relativistic corrections. The $S$-wave component is
\begin{equation}
\frac13 q^2_\perp \slashed{\epsilon}_{f}
\left(\frac{1}{M_{f}}D_3-\frac{\slashed{P}_{f}}{M_{f}^2}D_4\right),
\end{equation}
while the $D$-wave component is
\begin{equation}
\biggl(q_{_{f\perp}}\cdot\epsilon_{_f}\,\slashed{q}_{f\perp}
-\frac13 q_{f_{\perp}}^2 \slashed{\epsilon}_{f}\biggr)
\biggl(\frac{1}{M_{f}}D_3-\frac{\slashed{P}_{f}}{M_{f}^2}D_4\biggr).
\end{equation}
As will be seen from the results below, for a meson dominated by the \(^3S_1\) wave, the $D$-wave contribution, i.e., the contribution from the \(D_3\) and \(D_4\) terms, is very small and can be neglected.

\subsection{Form factors}
Substituting the positive-energy wave function of the initial meson, Eq.~\eqref{eq:1+++}, and the final-state wave function, Eq.~\eqref{eq:0-++} or Eq.~\eqref{eq:1-++}, into the hadronic transition amplitude formula, Eq.~\eqref{eq:m}, and integrating over the relative momentum, we obtain the transition amplitude expressed in terms of form factors. For the radiative decay \(1P_1\to B_c\gamma\), the corresponding \(1^+\to0^-\) transition amplitude is
\begin{equation}
	\mathcal{M}^\xi_{1^+\rightarrow0^{-}} = \epsilon^\xi ~s_{1} + P^\xi\; P_{f}\cdot\epsilon\; s_2 + P_f^\xi\; P_{f}\cdot\epsilon\; s_3
	\label{eq:mxi0}
\end{equation}
where \(\epsilon\) is the polarization vector of the initial \(1^+\) meson, and \(s_i\) (\(i=1,2,3\)) are form factors that depend on the initial and final four-momenta. 

For electromagnetic decays, the transition amplitude must satisfy the gauge-invariance condition, which implies that these three form factors are not all independent. Under the gauge-invariance condition, i.e., requiring
\begin{equation}
\mathcal{M}^\xi\cdot(P_\xi-P_{f\xi})=0,
\end{equation}
we obtain the relations among the form factors,
\begin{equation}
	s_{1}=s_2\;(M^2-ME_{f})+s_3\;(ME_{f}-M^2_{f}).
\end{equation}

For the \(1^+\to1^-\) transition, e.g., the decay \(1P_1'\to B_c^*\gamma\), the transition amplitude is expressed in terms of form factors as
\begin{equation}
	\begin{aligned}
		\mathcal{M}^\xi_{1^+\rightarrow1^{-}}
		&= \varepsilon^{\xi\epsilon\epsilon_{f}P}\; t_{1}
		+ \varepsilon^{\xi\epsilon\epsilon_{f}P_{f}}\; t_{2}
		+ P^\xi\;\varepsilon^{\epsilon\epsilon_{f}PP_{f}}\; t_{3} \\
		&+ P_{f}^\xi\;\varepsilon^{\epsilon\epsilon_{f}PP_{f}}\; t_{4}
		+ P\epsilon_{f}\;\varepsilon^{\xi\epsilon P P_{f}}\; t_{5}
		+ P_{f}\epsilon\;\varepsilon^{\xi\epsilon_{f} P P_{f}}\; t_{6};
	\end{aligned}
	\label{eq:mxi1}	
\end{equation}
where \(\epsilon_f\) is the polarization vector of the final vector meson. The quantities \(t_i\) (\(i=1,2,\ldots,6\)) are form factors. In the above formulas, we have used some abbreviations, e.g.,
\[
\varepsilon^{\xi\epsilon\epsilon_f P}\equiv {\varepsilon^{\xi\alpha\beta\rho}\; \epsilon_{\alpha}{\epsilon_f}_{\beta}P_{\rho}},~~
\varepsilon^{\epsilon\epsilon_f PP_f}\equiv \varepsilon^{\alpha\beta\rho\sigma}\; \epsilon_{\alpha}{\epsilon_f}_{\beta}P_{\rho}{P_f}_{\sigma}.
\] Similarly, the gauge-invariance condition requires the form factors to satisfy the following relations,
\begin{equation}
	-t_1=t_2+t_3\;(M^2-ME_{f})+t_4\;(ME_{f}-M^2_{f}).
\end{equation}

\section{Numerical results}
\label{sec:results}
\subsection{Mass spectrum and mixing angle}
The $B_c(1P)$ complex has been observed by the LHCb collaboration through the radiative decay $B_c(1P)\to B_c\gamma$, with a significance exceeding $7\sigma$~\cite{LHCb2025,observe1p2025}.
The spectrum can be described by an effective two‑peak fit model giving peak positions
\begin{eqnarray*}
	M_1 &=& 6704.8\pm 5.5\pm 2.8\pm 0.3\ \mathrm{MeV}/c^2, \\
	M_2 &=& 6752.4\pm 9.5\pm 3.1\pm 0.3\ \mathrm{MeV}/c^2.
\end{eqnarray*}
Nevertheless, the current experimental data cannot resolve the individual states, and neither their separate masses nor the \(^1P_1 - ^3P_1\) mixing angle can yet be extracted from experiment. Therefore, in our calculation we adopt the theoretically predicted masses of the \(1P\) and \(2P\) states. 

Table~\ref{tab:input_param} lists some parameters used in our calculation, including the quark and meson masses. Our results are mainly based on our previous work \cite{bcmass}. For comparison, we also collect results from other theoretical approaches in Table~\ref{tab:input_param}. We note that although the models differ and the quark masses and other parameters adopted vary, all \(B_c\) states are doubly heavy mesons, so relativistic and QCD corrections are relatively small; consequently, the mass predictions of the various models lie in a narrow range and are very close to one another. This indicates that, although at lowest order the radiative decay rate is proportional to the third power of the photon energy \cite{Godfrey2004}, the differences in the meson masses have little effect on the predictions of the various models.

\begin{table}[htbp]
	\centering
	\footnotesize
	\renewcommand{\arraystretch}{1.3}
	\setlength{\tabcolsep}{3pt}
	\caption{Theoretical predictions for the \(B_c\) mass spectra (GeV) and mixing angles from various models. The quark masses (GeV) adopted in each model are listed in the last columns.}
	\begin{tabular}{l c c c c c c c c c c}
		\hline\hline
		& \textbf{Quantity} & \textbf{Ours(\cite{bcmass})} & \textbf{\cite{litingyan23}} & \textbf{\cite{lixuejian23}} & \textbf{\cite{india2024}} & \textbf{\cite{Liqi2019}} & \textbf{\cite{Godfrey2004}} & \textbf{\cite{Ebert2002}} & \textbf{\cite{6737-3743}} & \textbf{\cite{6748-6759}} \\
		\hline
		\multirow{4}{*}{Initial-state masses}
		& $m(1P_1)$          & $6.739$ & $6.770$ & $6.745$ & $6.729$ & $6.757$ & $6.741$ & $6.734$ & $6.738$ & $6.748$ \\
		& $m(1P_1')$         & $6.748$ & $6.761$ & $6.754$ & $6.744$ & $6.776$ & $6.750$ & $6.749$ & $6.743$ & $6.759$ \\
		\cline{2-11}
		& $m(2P_1)$          & $7.144$ & $7.164$ & $7.125$ & $7.168$ & $7.134$ & $7.145$ & $7.126$ & $7.160$ & $7.134$ \\
		& $m(2P_1')$         & $7.149$ & $7.156$ & $7.133$ & $7.186$ & $7.150$ & $7.150$ & $7.145$ & $7.166$ & $7.142$ \\
		\hline
		\multirow{4}{*}{Final-state masses}
		& $m_{B_c(1^1S_0)}$  & $6.277$ & $6.269$ & $6.271$ & $6.273$ & $6.271$ & $6.271$ & $6.270$ & $6.274$ & $6.279$ \\
		& $m_{B_c^*(1^3S_1)}$& $6.332$ & $6.322$ & $6.338$ & $6.328$ & $6.326$ & $6.338$ & $6.332$ & $6.330$ & $6.361$ \\
		\cline{2-11}
		& $m_{B_c(2^1S_0)}$  & $6.867$ & $6.886$ & $6.855$ & $6.879$ & $6.871$ & $6.855$ & $6.835$ & $6.871$ & $6.860$ \\
		& $m_{B_c^*(2^3S_1)}$& $6.911$ & $6.907$ & $6.886$ & $6.912$ & $6.890$ & $6.887$ & $6.881$ & $6.901$ & $6.901$ \\
		\hline
		\multirow{2}{*}{Mixing angle}
		& $\theta_{1P}$     & $32.2^\circ$ & $-24.3^\circ$ & $35.2^\circ$ & $43.2^\circ$ & $35.5^\circ$ & $22.4^\circ$ & $20.5^\circ$ & $4.82^\circ$ & - \\
		& $\theta_{2P}$     & $30.9^\circ$ & $-28.4^\circ$ & $26.5^\circ$ & $41.7^\circ$ & $38.0^\circ$ & $18.9^\circ$ & $23.2^\circ$ & $12.1^\circ$ & - \\
		\hline
		\multirow{2}{*}{Quark masses}
		& $m_c$              & $1.62$ & $1.984$ & $1.628$ & $1.46$ & $1.483$ & $1.628$ & $1.55$ & $1.5$ & $1.517$ \\
		& $m_b$              & $4.96$ & $5.368$ & $4.977$ & $4.68$ & $4.852$ & $4.977$ & $4.88$ & $4.8$ & $4.859$ \\
		\hline
	\end{tabular}
	\label{tab:input_param}
\end{table}

However, as can be seen from Table~\ref{tab:input_param}, the predicted values of the mixing angle differ considerably among the models. Our result for the \(1P\) mixing angle, \(32.2^\circ\), is relatively close to the value \(35.2^\circ\) from Ref.~\cite{lixuejian23} and \(35.5^\circ\) from Ref.~\cite{Liqi2019}. Ref.~\cite{india2024} obtained the largest mixing angle, \(43.2^\circ\), while Ref.~\cite{6737-3743} obtained a very small mixing angle of only \(4.82^\circ\). Refs.~\cite{litingyan23}, \cite{Godfrey2004}, and \cite{Ebert2002} obtained similar mixing angles, ranging from \(20.5^\circ\) to \(24.3^\circ\). As mentioned earlier, in the E1 limit, \(B_c(^3P_1)\) can decay radiatively only to \(B_c^*(^3S_1)\), while \(B_c(^1P_1)\) can decay only to \(B_c(^1S_0)\). Therefore, the spread in the mixing angle between the \(^3P_1\) and \(^1P_1\) components will have a strong impact on the decay widths. We will discuss this in detail later.

We note that the \(1P\) mixing angle obtained in Ref.~~\cite{litingyan23} is \(-24.3^\circ\). One possible reason is that the \(B_c^-\) meson calculated there has the opposite charge to the \(B_c^+\) meson used in other calculations. Another possible reason, pointed out in Ref.~\cite{Wang:2022tuy}, is that in some regions of the model parameter space the mass ordering of the physical mesons after mixing can be inverted, in which case the mixing angle also changes sign. As can be seen from Table~\ref{tab:input_param}, in their results the mass of \(1P'\) is larger than that of \(1P\), which is opposite to the results of other theories. This suggests that the mass ordering of the two mesons is very likely inverted in the results of Ref.~~\cite{litingyan23}.

\subsection{Electromagnetic decay widths}

\subsubsection{$B_c(1P)$ and $B_c(1P')$}
 
Our calculated radiative decay widths for \(B_c(1P)\) and \(B_c(1P')\) decaying to \(B_c\gamma\) and \(B_c^*\gamma\) are given in Table~\ref{tab:1Pdecay}. For comparison, several other theoretical results are also listed in the same table. 
The resulting pattern is characteristic: \(1P_1\) state has a relatively larger \(B_c^*\gamma\) width, while \(1P_1'\) has a much larger \(B_c\gamma\) width, so the two channels are complementary probes of the mixing angle. Because the two states are close in mass, their direct peaks may overlap; the calculated widths provide the relative normalizations needed for a future double-peak fit. In our calculation, to examine the sensitivity of the results to the parameters, we randomly varied the quark masses and all model parameters by \(\pm5\%\) around their central values; the uncertainties shown in the table were obtained in this way.

To see the details,
considering first the \(B_c(1P)\to B_c^*\gamma\) channel: our result, \(44.1^{+2.6}_{-2.9}\) keV, agrees well only with the \(47.8\) keV result of Ref.~\cite{lixuejian23}. Next, for \(B_c(1P)\to B_c\gamma\), our result, \(35.6^{+2.0}_{-2.1}\) keV, agrees well with both the \(30.1\) keV result of Ref.~\cite{lixuejian23} and the \(35\) keV result of Ref.~\cite{Liqi2019}. For the decay of the \(1P'\) state, \(B_c(1P')\to B_c^*\gamma\), our result, \(27.4^{+1.8}_{-1.9}\) keV, agrees well only with the \(25.6\) keV result of Ref.~\cite{lixuejian23}. For \(B_c(1P')\to B_c\gamma\), our result, \(74.7^{+4.7}_{-4.2}\) keV, is very close to the results of Refs.~\cite{litingyan23,lixuejian23,india2024,Liqi2019,Godfrey2004}. However, the above conclusions are based on considering each decay channel separately. To examine the effect of the mixing angle, we need to consider the four decay channels collectively.

\begin{table}[htbp]
	\centering
	\renewcommand{\arraystretch}{1.25}
	\caption{Radiative decay widths for \(B_c(1P,1P')\to B^{(*)}_c(1S)\gamma\) predicted by different theoretical models, in units of keV.}
	\begin{tabular}{|c|c|c|c|c|c|c|c|c|c|}
		\hline\hline
		\textbf{initial} & \textbf{final} & \textbf{ours} & \cite{litingyan23} & \cite{lixuejian23} & \cite{india2024} & \cite{Liqi2019} & \cite{Godfrey2004} & \cite{Ebert2002} & \cite{Gershtein:1994dxw} \\
		\hline
		\multirow{2}{*}{$B_{c}(1P)$}
		& $B_{c}^*(1^3S_{1})$ & $44.1^{+2.6}_{-2.9}$ & 71.52 & 47.8 & 58 & 70 & 60 & 78.9 & 77.8 \\
		\cline{2-10}
		& $B_{c}(1^1S_{0})$ & $35.6^{+2.0}_{-2.1}$ & 16.5 & 30.1 & 61 & 35 & 13 & 18.4 & 11.6 \\
		\hline\hline
		\multirow{2}{*}{$B_{c}(1P')$}
		& $B_{c}^*(1^3S_{1})$ & $27.4^{+1.8}_{-1.9}$ & 13.75 & 25.6 & 57 & 40 & 11 & 13.6 & 8.1 \\
		\cline{2-10}
		& $B_{c}(1^1S_{0})$ & $74.7^{+4.7}_{-4.2}$ & 76.5 & 64.0 & 77 & 74 & 80 & 132 & 131.1 \\
		\hline\hline
	\end{tabular}
	\label{tab:1Pdecay}
\end{table}

As noted earlier, our mixing angle of \(32.2^\circ\) is relatively close to \(35.2^\circ\) in Ref.~\cite{lixuejian23} and \(35.5^\circ\) in Ref.~\cite{Liqi2019}. Overall, our results for the four decay channels indeed agree best with those of Ref.~\cite{lixuejian23}. Compared with Ref.~\cite{Liqi2019}, the results for the two \(B_c(1P,1P')\to B_c\gamma\) channels agree well, while the \(B_c(1P,1P')\to B_c^*\gamma\) results show differences. In addition, the mixing angles of Refs.~\cite{litingyan23}, \cite{Godfrey2004}, and \cite{Ebert2002} are \(24.3^\circ\), \(22.4^\circ\), and \(20.5^\circ\), respectively, and are very close to one another. In terms of the widths, except for the \(B_c(1P')\to B_c\gamma\) result of \(132\) keV from Ref.~\cite{Ebert2002} and \(131.1\) keV from Ref.~\cite{Gershtein:1994dxw}, which are much larger and does not agree, the other results agree well. This shows that the mixing angle indeed plays a decisive role in the radiative decays of \(B_c(1P)\) and \(B_c(1P')\).

\begin{table}[htbp]
	\centering
	\renewcommand{\arraystretch}{1.25}
	\caption{Model mixing angle \(\theta_{1P}\), the angle ratios, the width ratios, and the angles $\theta^{a,b}_{1P}$ extracted from the width ratios.}
	\begin{tabular}{|c|c|c|c|c|c|c|c|c|}
		\hline\hline
		  & \textbf{ours} & \cite{litingyan23} & \cite{lixuejian23} & \cite{india2024} & \cite{Liqi2019} & \cite{Godfrey2004} & \cite{Ebert2002} & \cite{Gershtein:1994dxw} \\
		\hline
 $\theta_{1P}$     & $32.2^\circ$ & $-24.3^\circ$ & $35.2^\circ$ & $43.2^\circ$ & $35.5^\circ$ & $22.4^\circ$ & $20.5^\circ$ &$17.1^\circ$\\
$\frac{\text{cos}^2\theta_{1P}}{\text{sin}^2\theta_{1P}}$
&2.52&4.91&2.01&1.13&1.97&5.89&7.15&10.6\\  \hline		
$\frac{\Gamma(B_{c}(1P)\to B_{c}^*(1^3S_{1})\gamma)}{\Gamma(B_{c}(1P')\to B_{c}^*(1^3S_{1})\gamma)}$
&1.61&5.20&1.87&1.02&1.75&5.45&5.80&9.60\\	
$\theta^{a}_{1P}$
&$38.2^\circ$ &$-23.7^\circ$ &$36.2^\circ$ &$44.7^\circ$ &$37.1^\circ$ &$23.2^\circ$ &$22.6^\circ$ &$17.9^\circ$\\\hline	
\hline
		
$\frac{\text{sin}^2\theta_{1P}}{\text{cos}^2\theta_{1P}}$
&0.397&0.204&0.498&0.882&0.509&0.170&0.140&0.0946\\  \hline		
$\frac{\Gamma(B_{c}(1P)\to B_{c}(1^1S_{0})\gamma)}{\Gamma(B_{c}(1P')\to B_{c}(1^1S_{0})\gamma)}$
&0.477&0.216&0.470&0.792&0.473&0.163&0.139&0.0885\\
$\theta^{b}_{1P}$
&$34.6^\circ$ &$-24.9^\circ$ &$34.4^\circ$ &$41.7^\circ$ &$34.5^\circ$ &$22.0^\circ$ &$20.5^\circ$ &$16.6^\circ$\\\hline
\hline
	\end{tabular}
	\label{tab:1ratio}
\end{table}

Noting that in the E1 limit, a pure \(^3P_1\) state can decay radiatively only to \(B_c^*\gamma\), while a pure \(^1P_1\) state can decay only to \(B_c\gamma\), that is only the \(B_c(^3P_1)\to B_c^*(^3S_1)\gamma\) and \(B_c(^1P_1)\to B_c(^1S_0)\gamma\) transitions are allowed. Using the mixing formula, Eq.~(\ref{mix1}), we obtain
$$
\Gamma(B_c(1P_1)\to B_c^*(^3S_1)\gamma)
\propto \cos^2\theta\,\Gamma(B_c(^3P_1)\to B_c^*(^3S_1)\gamma),
$$
and 
$$
\Gamma(B_c(1P_1')\to B_c^*(^3S_1)\gamma)
\propto \sin^2\theta\,\Gamma(B_c(^3P_1)\to B_c^*(^3S_1)\gamma),
$$
so from their ratio in the E1 limit,  we obtain the relation
\begin{equation}\label{ratio1}
\frac{\Gamma(B_c(1P_1)\to B_c^*(^3S_1)\gamma)}
{\Gamma(B_c(1P_1')\to B_c^*(^3S_1)\gamma)}=\frac{\cos^2\theta_{1P}}{\sin^2\theta_{1P}}.
\end{equation}
Similarly, we have 
\begin{equation}\label{ratio2}
\frac{\Gamma(B_c(1P_1)\to B_c(^1S_0)\gamma)}
{\Gamma(B_c(1P_1')\to B_c(^1S_0)\gamma)}=\frac{\sin^2\theta_{1P}}{\cos^2\theta_{1P}}.
\end{equation}
So to extract information about the mixing angle, in Table~\ref{tab:1ratio}, we present all these ratios.

As can be seen from Table~\ref{tab:1ratio}, for $\frac{\text{cos}^2\theta_{1P}}{\text{sin}^2\theta_{1P}}$ and $\frac{\Gamma(B_c(1P)\to B_c^*\gamma)}{\Gamma(B_c(1P')\to B_c^*\gamma)}$, except for our result, where the two ratios are \(2.52\) vs. \(1.61\), and the result of Ref.~\cite{Ebert2002}, where they are \(7.15\) vs. \(5.80\), the other theoretical values of these two ratios are all very close to each other, for example, 2.01 vs. 1.87 in Ref. \cite{lixuejian23} and 5.89 vs. 5.45 in \cite{Godfrey2004}. In our result and that of Ref.~\cite{Ebert2002}, these two ratios differ considerably. The main reason is that both our calculation and that of Ref.~\cite{Ebert2002} are relativistic; only in the nonrelativistic limit, or at leading order in E1 limit, do these two ratios become equal. Our result and that of Ref.~\cite{Ebert2002} show that the relativistic corrections in the radiative decays considered here cannot be neglected. We will discuss this in more detail later.

We also note that, the ratios \(\frac{\cos^2\theta_{1P}}{\sin^2\theta_{1P}}\) or \(\frac{\sin^2\theta_{1P}}{\cos^2\theta_{1P}}\) obtained for different mixing angles differ significantly, and these ratios amplify the effect of the angle. For example, \(32.2^\circ\) and \(35.2^\circ\) are relatively close, but the corresponding values of \(\frac{\cos^2\theta_{1P}}{\sin^2\theta_{1P}}\) are \(2.52\) versus \(2.01\), so the two can be clearly distinguished. Therefore, to extract the mixing angle, studying the ratios \(\frac{\cos^2\theta_{1P}}{\sin^2\theta_{1P}}\) or \(\frac{\sin^2\theta_{1P}}{\cos^2\theta_{1P}}\), or the width ratios in the table, is a more suitable choice. 
To better assess the ability of the width ratios to extract the mixing angle, we use the ratio
\begin{equation}
\frac{\Gamma(B_c(1P)\to B_c^*(^3S_1)\gamma)}
{\Gamma(B_c(1P')\to B_c^*(^3S_1)\gamma)}
\equiv
\frac{\cos^2\theta^{a}_{1P}}{\sin^2\theta^{a}_{1P}}
\end{equation}
to define the theoretical angle \(\theta^{a}_{1P}\) and solve for it; the results are listed in the row below the width values in Table~\ref{tab:1ratio}. Similarly, from the relation
\begin{equation}
\frac{\Gamma(B_c(1P)\to B_c(^1S_0)\gamma)}
{\Gamma(B_c(1P')\to B_c(^1S_0)\gamma)}
\equiv
\frac{\sin^2\theta^{b}_{1P}}{\cos^2\theta^{b}_{1P}},
\end{equation}
we can also solve for a value of \(\theta^{b}_{1P}\), with the results listed in the last row of the table. The results show that, both $\theta^{a}_{1P}$ and $\theta^{b}_{1P}$ extracted in most theoretical models agree well with $\theta_{1P}$. This demonstrates that the method we propose for extracting the mixing angle from the width ratio is highly effective.

Of course, the experimental and full theoretical widths contain not only the E1 contribution but also higher-order contributions such as M2, which leads to a difference between the width ratios and the angular ratios. In particular, our result for
$\frac{\Gamma(B_c(1P)\to B_c^*(^3S_1)\gamma)}
{\Gamma(B_c(1P')\to B_c^*(^3S_1)\gamma)}$
is \(1.61\) (\(\theta^{Th}_{1P}=38.2^\circ\)), compared with \(2.52\) (\(\theta_{1P}=32.2^\circ\)) for \(\frac{\cos^2\theta_{1P}}{\sin^2\theta_{1P}}\). However, it is possible to isolate the E1 transition, which would greatly reduce this difference. We will discuss this in detail later.

\subsubsection{$B_c(2P)$ and $B_c(2P')$}

In addition to radiative decays to \(B_c(1S)\) and \(B_c^*(1S)\), \(B_c(2P)\) and \(B_c(2P')\) can also decay to \(B_c(2S)\) and \(B_c^*(2S)\). Our results and several other theoretical results are summarized in Table~\ref{tab:2Pdecay}. 
From the table, it can be seen that, the largest radiative decay channel of \(B_c(2P)\) should be \(B_c^*(2S)\gamma\). The widths quoted in the table range from \(25.7\) to \(45\) keV, and our result, \(25.7^{+1.9}_{-2.0}\) keV, is the smallest. The largest decay channel of \(B_c(2P')\) should be \(B_c(2S)\gamma\), with values ranging from \(36\) to \(72.5\) keV, and ours is \(46.1\pm3.0\) keV. 

These theoretical results in the table show that the decay patterns of \(B_c(2P)\) and \(B_c(2P')\) are not as clear as those of \(B_c(1P)\) and \(B_c(1P')\), and are difficult to summarize. The main reason is that the radial wave functions of both the \(2P\) and \(2S\) states contain a node, and the contributions to the transition amplitude from the wave function on either side of the node have opposite signs, the results are therefore sensitive to the node position. Since the node position differs among theoretical models, this also strongly affects the calculated widths. Overall, the \(2P\) meson transitions are strongly affected by both the node position and the mixing angle, so the resulting pattern is relatively difficult to summarize.

\begin{table}[htbp]
	\centering
	\renewcommand{\arraystretch}{1.25}
	\caption{Radiative decay widths for \(B_c(2P,2P')\to B^{(*)}_c(2S,1S)\gamma\) predicted by different theoretical models, in units of keV.}
	\begin{tabular}{|c|c|c|c|c|c|c|c|c|c|}
		\hline\hline
		\textbf{initial} & \textbf{final} & \textbf{ours} & \cite{litingyan23} & \cite{lixuejian23} & \cite{india2024} & \cite{Liqi2019} & \cite{Godfrey2004} & \cite{Ebert2002} & \cite{Gershtein:1994dxw} \\
		\hline
		\multirow{4}{*}{$B_{c}(2P)$}
		& $B_{c}^*(2^3S_{1})$ & $25.7^{+1.9}_{-2.0}$ & 38.48 & 35.1 & 41 & 34 & 45 & 37.9 & 32.1 \\
		\cline{2-10}
		& $B_{c}(2^1S_{0})$ & $18.9^{+0.9}_{-1.0}$ & 13.62 & 9.7 & 39 & 19 & 5.7 & 11.7 & 8.1 \\
		\cline{2-10}
		& $B_{c}^*(1^3S_{1})$ & $4.86^{+0.45}_{-0.42}$ & 14.67 & 3.8 & 11 & 40 & 5.4 & $-$ & 15.3 \\
		\cline{2-10}
		& $B_{c}(1^1S_{0})$ & $3.89^{+0.15}_{-0.23}$ & 7.32 & 3.5 & 16 & 25 & 2.1 & $-$ & 3.1 \\
		\hline\hline
		\multirow{4}{*}{$B_{c}(2P')$}
		& $B_{c}^*(2^3S_{1})$ & $12.2^{+0.6}_{-0.7}$ & 8.8 & 9.6 & 40 & 25 & 5.5 & 9.07 & 5.9 \\
		\cline{2-10}
		& $B_{c}(2^1S_{0})$ & $46.1^{+3.0}_{-3.0}$ & 43 & 42.4 & 58 & 36 & 52 & 72.5 & 58.0 \\
		\cline{2-10}
		& $B_{c}^*(1^3S_{1})$ & $3.35^{+0.20}_{-0.20}$ & 4.17 & 1.0 & 9.2 & 26 & 0.6 & $-$ & 2.5 \\
		\cline{2-10}
		& $B_{c}(1^1S_{0})$ & $9.85^{+0.29}_{-0.33}$ & 24.42 & 14.6 & 21 & 44 & 19 & $-$ & 20.1 \\
		\hline\hline
	\end{tabular}
	\label{tab:2Pdecay}
\end{table}

However, we still aim to extract information about the mixing angle from the decays. To this end, we calculate several ratios similar to those presented in Table~\ref{tab:1ratio}. In the E1 limit, we have the following relations:
\begin{equation}\label{ratio3}
\frac{\Gamma(B_c(2P)\to B_c^*(2^3S_1)\gamma)}
{\Gamma(B_c(2P')\to B_c^*(2^3S_1)\gamma)}
=
\frac{\Gamma(B_c(2P)\to B_c^*(1^3S_1)\gamma)}
{\Gamma(B_c(2P')\to B_c^*(1^3S_1)\gamma)}
=
\frac{\cos^2\theta_{2P}}{\sin^2\theta_{2P}},
\end{equation}
and
\begin{equation}\label{ratio4}
\frac{\Gamma(B_c(2P)\to B_c(2^1S_0)\gamma)}
{\Gamma(B_c(2P')\to B_c(2^1S_0)\gamma)}=
\frac{\Gamma(B_c(2P)\to B_c(1^1S_0)\gamma)}
{\Gamma(B_c(2P')\to B_c(1^1S_0)\gamma)}=
\frac{\sin^2\theta_{2P}}{\cos^2\theta_{2P}}.
\end{equation}
The theoretical results from different models for these width ratios and angular ratios are listed in Table~\ref{tab:2ratio}.

As can be seen from the table, the width ratios given by most theoretical groups reflect the mixing-angle information rather well; i.e., they are consistent with the relations given by Eq.~(\ref{ratio3}) or Eq.~(\ref{ratio4}) in the E1 limit. In contrast, in our results the ratio
$\frac{\Gamma(B_c(2P)\to B_c^*(1^3S_1)\gamma)}
{\Gamma(B_c(2P')\to B_c^*(1^3S_1)\gamma)}
$ is \(1.45\), which shows the largest deviation from the corresponding angular ratio
$\frac{\cos^2\theta_{2P}}{\sin^2\theta_{2P}}=2.79$.
Our results therefore indicate that relativistic corrections are relatively important in this process; in other words, the contributions of higher-order corrections such as M2 cannot be neglected.

\begin{table}[htbp]
	\centering
	\renewcommand{\arraystretch}{1.25}
	\caption{Model mixing angle \(\theta_{2P}\), the angle ratios, the width ratios, and the angles $\theta^{a,b,c,d}_{2P}$ extracted from the width ratios.}
	\begin{tabular}{|c|c|c|c|c|c|c|c|c|}
		\hline\hline
		  & \textbf{ours} & \cite{litingyan23} & \cite{lixuejian23} & \cite{india2024} & \cite{Liqi2019} & \cite{Godfrey2004} & \cite{Ebert2002} & \cite{Gershtein:1994dxw} \\
		\hline
 $\theta_{2P}$     &  $30.9^\circ$ & $-28.4^\circ$ & $26.5^\circ$ & $41.7^\circ$ & $38.0^\circ$ & $18.9^\circ$ & $23.2^\circ$ &$21.8^\circ$\\		
$\frac{\text{cos}^2\theta_{2P}}{\text{sin}^2\theta_{2P}}$
&2.79&3.42&4.02&1.26&1.64&8.53&5.44&6.25\\  \hline		
$\frac{\Gamma(B_{c}(2P)\to B_{c}^*(2^3S_{1})\gamma)}{\Gamma(B_{c}(2P')\to B_{c}^*(2^3S_{1})\gamma)}$
&2.11&4.37&3.66&1.03&1.36&8.18&4.18&5.44\\
$\theta^{a}_{2P}$
&$34.5^\circ$ &$-25.6^\circ$ &$27.6^\circ$ &$44.6^\circ$ &$40.6^\circ$ &$19.3^\circ$ &$26.1^\circ$ &$23.2^\circ$\\\hline
$\frac{\Gamma(B_{c}(2P)\to B_{c}^*(1^3S_{1})\gamma)}{\Gamma(B_{c}(2P')\to B_{c}^*(1^3S_{1})\gamma)}$
&1.45&3.52&3.80&1.20&1.54&9.0&--&6.12\\
$\theta^{b}_{2P}$
&$39.7^\circ$ &$-28.1^\circ$ &$27.2^\circ$ &$42.4^\circ$ &$38.9^\circ$ &$18.4^\circ$ &-- &$22.0^\circ$\\\hline\hline
		
$\frac{\text{sin}^2\theta_{2P}}{\text{cos}^2\theta_{2P}}$
&0.358&0.292&0.249&0.794&0.610&0.117&0.184&0.160\\  \hline		
$\frac{\Gamma(B_{c}(2P)\to B_{c}(2^1S_{0})\gamma)}{\Gamma(B_{c}(2P')\to B_{c}(2^1S_{0})\gamma)}$
&0.410&0.317&0.229&0.672&0.528&0.110&0.161&0.140\\
$\theta^{c}_{2P}$
&$32.6^\circ$ &$-29.4^\circ$ &$25.6^\circ$ &$39.3^\circ$ &$36.0^\circ$ &$18.3^\circ$ &$21.9^\circ$ &$20.5^\circ$\\\hline
$\frac{\Gamma(B_{c}(2P)\to B_{c}(1^1S_{0})\gamma)}{\Gamma(B_{c}(2P')\to B_{c}(1^1S_{0})\gamma)}$
&0.395&0.30&0.240&0.762&0.568&0.111&--&0.154\\
$\theta^{d}_{2P}$
&$32.1^\circ$ &$-28.7^\circ$ &$26.1^\circ$ &$41.1^\circ$ &$37.0^\circ$ &$18.4^\circ$ &-- &$21.4^\circ$\\\hline\hline
	\end{tabular}
	\label{tab:2ratio}
\end{table}

Although the width behavior in Table~\ref{tab:2Pdecay}  is difficult to summarize because of the combined effect of the mixing angle and the node structure, the ratio results in Table~\ref{tab:2ratio} are not affected by the node and can be used to extract mixing-angle information. For this purpose, we give the following definitions:
\begin{equation}
\begin{aligned}
\frac{\Gamma(B_c(2P)\to B_c^*(2^3S_1)\gamma)}
{\Gamma(B_c(2P')\to B_c^*(2^3S_1)\gamma)}
&\equiv
\frac{\cos^2\theta^{a}_{2P}}{\sin^2\theta^{a}_{2P}},
\qquad
\frac{\Gamma(B_c(2P)\to B_c^*(1^3S_1)\gamma)}
{\Gamma(B_c(2P')\to B_c^*(1^3S_1)\gamma)}
\equiv
\frac{\cos^2\theta^{b}_{2P}}{\sin^2\theta^{b}_{2P}},\\[6pt]
\frac{\Gamma(B_c(2P)\to B_c(2^1S_0)\gamma)}
{\Gamma(B_c(2P')\to B_c(2^1S_0)\gamma)}
&\equiv
\frac{\sin^2\theta^{c}_{2P}}{\cos^2\theta^{c}_{2P}},
\qquad
\frac{\Gamma(B_c(2P)\to B_c(1^1S_0)\gamma)}
{\Gamma(B_c(2P')\to B_c(1^1S_0)\gamma)}
\equiv
\frac{\sin^2\theta^{d}_{2P}}{\cos^2\theta^{d}_{2P}}.
\end{aligned}
\end{equation}
From these relations, the mixing angles \(\theta^{a}_{2P}\), \(\theta^{b}_{2P}\), \(\theta^{c}_{2P}\), and \(\theta^{d}_{2P}\) can be extracted from the different processes, and the results are also given in Table~\ref{tab:2ratio}. 

Comparing \(\theta^{a}_{2P}\), \(\theta^{b}_{2P}\), \(\theta^{c}_{2P}\), and \(\theta^{d}_{2P}\) with \(\theta_{2P}\), we find that most of the values obtained from the various theories are basically consistent with \(\theta_{2P}\). 
The values we extract, \(\theta^{c}_{2P}=32.6^\circ\) and \(\theta^{d}_{2P}=32.1^\circ\), agree reasonably well with \(\theta_{2P}=30.9^\circ\), whereas \(\theta^{a}_{2P}=34.5^\circ\) and \(\theta^{b}_{2P}=39.7^\circ\) do not agree as well, especially the latter. This indicates that the results deviate considerably from the E1 limit and that higher-order corrections such as M2 are important. Other relativistic theoretical results also reflect this; for example, the value \(\theta^{a}_{2P}=26.1^\circ\) extracted from the results of Ref.~\cite{Ebert2002} differs from \(\theta_{2P}=23.2^\circ\) by nearly \(3^\circ\). We will discuss this issue in detail in the next subsection.

\subsection{Partial wave contributions and the E1 decay}

In the nonrelativistic description, mesons are conventionally labeled by \(^{2S+1}L_J\). In the nonrelativistic limit, the \(^1S_0\) and \(^3S_1\) wave functions contain only an $S$ wave, while the \(^3P_1\) and \(^1P_1\) mesons, or their mixed physical states \(1P\) and \(1P'\), contain only a $P$ wave. Radiative electromagnetic decays calculated with such nonrelativistic wave functions contain only E1 transitions. However, if one starts from relativistic wave functions, the corresponding transition amplitude contains not only E1 but also higher-order, such as M2 contributions.

\begin{table}[htbp]
	\centering
	\footnotesize
	\renewcommand{\arraystretch}{1.3}
	\caption{Partial-wave contributions to the decay widths of $B_c(1P,1P')\to B^{(*)}_c(1S)\gamma$ (in keV). }
	\begin{tabular}{cccccc}
		\hline\hline
		Channel & Component & whole & $S'$ & $P'$  & $D'$  \\
		\hline
		\multirow{3}{*}{$B_c(1P)\to B_c^*(1^3S_1)\gamma$}
		& whole & 44.1 & 59.4 & 0.20 & $9.0\times10^{-5}$ \\
		& $P$  & 53.9 & 67.4 & 0.33 & $8.0\times10^{-5}$ \\
		& $D$  & 0.50 & 0.25 & $3.1\times10^{-2}$ & $6.1\times10^{-5}$ \\
		\hline
		\multirow{3}{*}{$B_c(1P)\to B_c(1^1S_0)\gamma$}
		& whole & 35.6 & 23.4 & 1.16 & \\
		& $P$ & 44.4 & 28.8 & 1.55 & \\
		& $D$ & 0.46 & 0.27 & $2.4\times10^{-2}$ & \\
		\hline
		\multirow{3}{*}{$B_c(1P')\to B_c^*(1^3S_1)\gamma$}
		& whole & 27.4 & 24.1 & 0.16 & $2.2\times10^{-4}$ \\
		& $P$ & 23.5 & 28.2 & 0.29 & $7.9\times10^{-5}$ \\
		& $D$ & 0.20 & 0.14 & 0.21 & $1.4\times10^{-4}$ \\
		\hline
		\multirow{3}{*}{$B_c(1P')\to B_c(1^1S_0)\gamma$}
		& whole & 74.7 & 57.0 & 1.05 & \\
		& $P$ & 70.1 & 65.0 & $5.9\times10^{-2}$ & \\
		& $D$ & 0.84 & $4.0\times10^{-2}$ & 0.53 & \\
		\hline\hline
	\end{tabular}
	\label{tab:Bc1Ppartialwave}
\end{table}

In our approach, the starting point is not the nonrelativistic \(^{2S+1}L_J\) classification but \(J^P\), from which we construct the relativistic wave functions. The resulting \(1^+\) meson wave function contains not only a nonrelativistic $P$ wave but also a relativistic $D$ wave. The \(1^-\) meson wave function contains not only a nonrelativistic $S$ wave but also relativistic $P$ and $D$ waves.  Similarly, the \(0^-\) meson wave function contains a nonrelativistic $S$ wave and a relativistic $P$ wave; see Sec.~\ref{sec:rel} for details. 

\begin{table}[htbp]
	\centering
	\scriptsize
	\renewcommand{\arraystretch}{1.3}
	\setlength{\tabcolsep}{5pt} 
	\caption{Partial-wave contributions to the decay widths of \(B_c(2P,2P')\to B^{(*)}_c(2S,1S)\gamma\) (in keV).}
	\begin{tabular}{cccccc}
		\hline\hline
		State & Component & whole & $S'$ & $P'$ & $D'$ \\
		\hline
		\multirow{3}{*}{$B_c(2P)\to B_c^*(2^3S_1)\gamma$}
		& whole & 25.7 & 32.6 & 0.13 & $3.9\times10^{-5}$ \\
		& $P$ & 27.5 & 34.8 & 0.11 & $4.7\times10^{-6}$ \\
		& $D$ & $3.2\times10^{-2}$ & $3.5\times10^{-2}$ & $3.9\times10^{-4}$ & $1.8\times10^{-5}$ \\
		\hline
		\multirow{3}{*}{$B_c(2P)\to B_c(2^1S_0)\gamma$}
		& whole & 18.9 & 13.5 & 0.39 & \\
		& $P$ & 20.9 & 15.1 & 0.40 & \\
		& $D$ & $4.8\times10^{-2}$ & $4.6\times10^{-2}$ & $2.0\times10^{-5}$ & \\
		\hline
		\multirow{3}{*}{$B_c(2P')\to B_c^*(2^3S_1)\gamma$}
		& whole & 12.2 & 11.4 & 0.26 & $2.2\times10^{-5}$ \\
		& $P$ & 10.4 & 12.6 & $8.3\times10^{-2}$ & $4.0\times10^{-6}$ \\
		& $D$ & $6.9\times10^{-2}$ & $6.2\times10^{-3}$ & $5.4\times10^{-2}$ & $3.9\times10^{-5}$ \\
		\hline
		\multirow{3}{*}{$B_c(2P')\to B_c(2^1S_0)\gamma$}
		& whole & 46.1 & 37.7 & 0.40 & \\
		& $P$ & 41.6 & 38.8 & $2.9\times10^{-2}$ & \\
		& $D$ & 0.10 & $1.9\times10^{-3}$ & 0.18 & \\
		\hline
		\multirow{3}{*}{$B_c(2P)\to B_c^*(1^3S_1)\gamma$}
		& whole & 4.86 & 9.50 & 0.47 & $7.0\times10^{-4}$ \\
		& $P$ & 3.07 & 11.4 & 2.10 & $5.1\times10^{-5}$ \\
		& $D$ & 0.20 & $8.5\times10^{-2}$ & 0.59 & $3.7\times10^{-4}$ \\
		\hline
		\multirow{3}{*}{$B_c(2P)\to B_c(1^1S_0)\gamma$}
		& whole & 3.89 & 4.18 & 0.40 & \\
		& $P$ & 2.65 & 4.85 & 0.14 & \\
		& $D$ & $9.1\times10^{-2}$ & $1.3\times10^{-2}$ & 0.21 & \\
		\hline
		\multirow{3}{*}{$B_c(2P')\to B_c^*(1^3S_1)\gamma$}
		& whole & 3.35 & 3.27 & 0.37 & $8.5\times10^{-5}$ \\
		& $P$ & 1.43 & 5.56 & 1.80 & $2.4\times10^{-4}$ \\
		& $D$ & 0.67 & 1.85 & 0.75 & $5.8\times10^{-4}$ \\
		\hline
		\multirow{3}{*}{$B_c(2P')\to B_c(1^1S_0)\gamma$}
		& whole & 9.85 & 4.44 & 1.02 & \\
		& $P$ & 12.5 & 14.1 & $1.4\times10^{-2}$ & \\
		& $D$ & 1.02 & 0.97 & 1.56 & \\
		\hline\hline
	\end{tabular}
	\label{tab:Bc2Ppartialwave}
\end{table}

To see the contributions of different partial waves to the widths, we present Tables~\ref{tab:Bc1Ppartialwave} and \ref{tab:Bc2Ppartialwave}. In these tables, to distinguish the partial waves in the initial- and final-state wave functions, we label the final-state partial waves with a prime; the columns correspond to the initial-state meson and the rows to the final-state meson. Here, ``whole'' means that the complete wave function is used; the ``$P$'' and ``$D$'' columns denote the contributions obtained by retaining only the $P$ or $D$ wave, and the rows have the same meaning. Thus, in the table, the entry in the ``$P$'' column and the ``$S'$'' row, i.e., \(P\times S'\), denotes the result obtained by retaining only the initial $P$ wave and the final \(S'\) wave, while ``\(\mathrm{whole}\times\mathrm{whole}\)'' is the full electromagnetic decay width we calculate. 

\begin{table}[htbp]
	\centering
	\renewcommand{\arraystretch}{1.25}
	\caption{Mixing angles predicted by our model and extracted from the EM and E1 decay widths.}
	\label{tab:E1decay}
	\begin{tabular}{|c|c|c|c|}
		\hline\hline
		\textbf{Model angle} & \textbf{Extracting angle} & \textbf{EM} & \textbf{E1} \\
		\hline
		\multirow{2}{*}{$\theta_{1P}=32.2^\circ$}
		& $\theta^a_{1P}$ & $38.2^\circ$ & $32.9^\circ$ \\
		\cline{2-4}
		& $\theta^b_{1P}$ & $34.6^\circ$ & $33.6^\circ$ \\
		\hline\hline
		\multirow{4}{*}{$\theta_{2P}=30.9^\circ$}
		& $\theta^a_{2P}$ & $34.5^\circ$ & $31.0^\circ$ \\
		\cline{2-4}
		& $\theta^b_{2P}$ & $39.7^\circ$ & $34.9^\circ$ \\
		\cline{2-4}
		& $\theta^c_{2P}$ & $32.6^\circ$ & $32.0^\circ$ \\
		\cline{2-4}
		& $\theta^d_{2P}$ & $32.1^\circ$ & $30.4^\circ$ \\
		\hline\hline
	\end{tabular}\label{tab:E1}
\end{table}

In Tables~\ref{tab:Bc1Ppartialwave} and \ref{tab:Bc2Ppartialwave}, since the initial $P$ wave and the final \(S'\) wave are both nonrelativistic partial waves in their respective meson wave functions, the \(P\times S'\) entry gives the nonrelativistic result for the corresponding process, corresponding to the E1 transition. That is, the E1 contribution can be separated from our calculated electromagnetic decay results. Since the relations in Eqs.~(\ref{ratio1})--(\ref{ratio2}) and Eqs.~(\ref{ratio3})--(\ref{ratio4}) are all obtained in the E1 limit, using these E1 transition results to extract the mixing angles should yield values closer to \(\theta_{1P}\) and \(\theta_{2P}\) than those extracted from the full width ratios in Tables~\ref{tab:1ratio} and \ref{tab:2ratio}. For this purpose, we present Table~\ref{tab:E1}. Its first column gives the mixing angles \(\theta_{1P}\) and \(\theta_{2P}\) directly from the theoretical models; the third column gives the mixing angles extracted from the full width ratios of the different processes, labeled ``EM'', which correspond to our results in Tables~\ref{tab:1ratio} and \ref{tab:2ratio}; and the last column gives the mixing angles extracted from the E1 decays separated from our results, labeled ``E1''. A comparison shows that all mixing angles extracted from the E1 transitions are closer to the model values than those extracted from the EM transitions. For example, our model gives \(\theta_{1P}=32.2^\circ\), while the full electromagnetic transition predicts \(\theta^{a}_{1P}=38.2^\circ\), which differs considerably; the E1 transition gives \(\theta^{a}_{1P}=32.9^\circ\), in excellent agreement with \(\theta_{1P}=32.2^\circ\).

\begin{table}[htp]
\footnotesize
\begin{center}
\caption{The EM multipole contributions (\(m=1,2;\ n\ge m\)).} 
\begin{tabular}{|c|c|c|c|c|}
\hline\hline
\textbf{Process}           &\textbf{E1}     &\textbf{M2}       &\textbf{E3 }       &\textbf{M4}     \\
\hline
~~~~~$B_c(nP,nP')\to B_c(m^1S_0)\gamma$~~~~~&$P\times S'$   &$P\times P'+D\times S'$&~~~~~~$D\times P'$~~~~~~&--      \\
$B_c(nP,nP')\to B_c^*(m^3S_1)\gamma$    & ~~~~~$P\times S'$~~~~~&$P\times P'+D\times S'$     &$P\times D'+D\times P'$&~~~~~~$D\times D'$~~~~~~ \\
\hline\hline
\end{tabular}\label{tab:E1M2}
\end{center}
\end{table}

In Tables~\ref{tab:Bc1Ppartialwave} and \ref{tab:Bc2Ppartialwave}, apart from the \(P\times S'\) entry, which corresponds to the nonrelativistic E1 transition, all other entries are relativistic corrections that give higher-order corrections. For example, \(P\times P'\) contributes to the M2 transition, \(P\times D'\) to the E3 transition, and so on. Of course, besides \(P\times P'\), \(D\times S'\) also contributes to M2. To distinguish the different transitions, following our previous work \cite{Pei:2025lny}, we present Table~\ref{tab:E1M2}, which separates the E1, M2, E3, and M4 contributions to the amplitude.

Comparing with Table~\ref{tab:E1M2}, we can see from the partial-wave contribution Tables~\ref{tab:Bc1Ppartialwave} and~\ref{tab:Bc2Ppartialwave} that in all processes the \(P\times S'\) term corresponds to the E1 transition and dominates in each decay channel. In the \(B_c(nP,nP')\to B_c(m^1S_0)\gamma\) decays (\(m=1,2;\ n\ge m\)), in addition to the leading-order E1 transition, there are higher-order M2 and E3 transitions. The individual M2 and E3 contributions are both much smaller than the E1 contribution, but which of M2 and E3 is larger depends on the specific process. In the \(B_c(nP,nP')\to B_c^*(m^3S_1)\gamma\) decays, in addition to the leading-order E1 transition, there are higher-order M2, E3, and M4 transitions. The contributions of the latter three are all much smaller than that of E1, and in general they follow the ordering \(M2>E3>M4\), but this is not absolute; there are exceptions.

\section{Summary}
\label{sec:summary}

The present work has two main goals: to provide a complete calculation of the electromagnetic radiative decays of the spin-orbit mixed \(B_c(1P_1,1P_1')\) and \(B_c(2P_1,2P_1')\) states, and to propose a reliable method for extracting the \(^1P_1\)-\(^3P_1\) mixing angle from these decays. Using the instantaneous Bethe-Salpeter equation, we have calculated the full electromagnetic widths, including the leading E1 transition and the higher-order M2, E3, and M4 multipoles. The relativistic wave functions constructed from \(J^P\) contain P- and D-wave components for the \(1^+\) states and S- and P-wave components for the \(0^-\) states; these components generate the higher multipoles and the relativistic corrections. The E1 contribution, represented by the \(P\times S'\) term, dominates all channels. The \(1P\) states exhibit the characteristic complementary pattern: \(B_c(1P_1)\) has a larger \(B_c^*\gamma\) width, while \(B_c(1P_1')\) has a much larger \(B_c\gamma\) width. This pattern is directly controlled by the \(^1P_1\)-\(^3P_1\) mixing angle. The \(2P\) decays are more complex because the radial wave functions contain a node; the contributions from the two sides of the node enter with opposite signs, so the widths are sensitive to the node position. Nevertheless, the ratio of the \(2P\) and \(2P'\) widths is much less affected by the node and remains useful for extracting the mixing angle.

Although the E1 contribution dominates, the higher multipoles and the interference among different partial waves are non-negligible. This is important for the second goal of this work: extracting the mixing angle. The relations between the width ratios and the mixing angle are derived in the E1 limit, so the full electromagnetic width ratios can deviate from the angular ratios. We therefore propose to isolate the E1 contribution and use the resulting width ratios. For the \(1P\) states, the full electromagnetic width ratio for \(\theta^{a}_{1P}\) gives \(38.2^\circ\), compared with the model value \(32.2^\circ\), while the E1-isolated ratio gives \(32.9^\circ\), in much better agreement. Similar improvements are found for the \(2P\) states. This demonstrates that separating the E1 contribution is essential for a reliable extraction of the mixing angle.

The predicted widths provide a theoretical template for interpreting the LHCb \(B_c(1P)\) data and for future searches. The direct \(B_c\gamma\) and cascade \(B_c^*\gamma\) channels can be used to design hard-photon and soft-photon analyses. For the \(2P\) states, the predicted \(B_c(2P_1)\to B_c^*(2S)\gamma\) and \(B_c(2P_1')\to B_c(2S)\gamma\) channels are particularly promising. Future measurements with higher statistics and improved photon resolution may resolve the \(1P_1\) and \(1P_1'\) states, determine the mixing angle, and test the relativistic wave functions.

\vspace{0.7cm} {\bf Acknowledgments}

This work was supported by the National Natural Science Foundation of China (NSFC) under the Grants No. 12575097, No. 12375085 and No. 12365013. Q. Li was supported by the National Key R\&D Program of China\,(2022YFA1604803) and the Natural Science Basic Research Program of Shaanxi\,(No.\,2025JC-YBMS-020). T. Wang was also supported by the Fundamental Research Funds for the Central Universities (2023FRFK06009). Z. Wang was also supported by the Natural Science Foundation
of Ningxia (2023AAC03276).

\appendix

\section{Coefficients of the positive‑energy wave functions}
\label{app:wavefunc}
In the wave function of the \(1^+\) meson, there are four independent radial wave functions \cite{liq1+}, denoted by \(f_1\), \(f_2\), \(g_1\), and \(g_2\). The coefficients of the positive-energy wave function of the \(1^+\) meson in Eq. (\ref{eq:1+++}) can be expressed in terms of these four radial wave functions as
\begin{equation}
\begin{aligned}
	\label{eq:A1}
		F_1 &= \dfrac{1}{2}\left(f_1 + f_2 \dfrac{\omega_1+\omega_2}{m_1+m_2}\right),\quad F_3 = -\dfrac{1}{2}\left(f_1 \dfrac{\omega_1-\omega_2}{m_1\omega_2+m_2\omega_1} + f_2 \dfrac{m_1-m_2}{m_1\omega_2+m_2\omega_1}\right),\\[4pt]
		F_2 &= \dfrac{1}{2M}\left(f_1 \dfrac{m_1+m_2}{\omega_1+\omega_2} + f_2\right),\quad F_4 = -\dfrac{1}{2M}\left(f_1 \dfrac{m_1+m_2}{m_1\omega_2+m_2\omega_1} + f_2 \dfrac{\omega_1+\omega_2}{m_1\omega_2+m_2\omega_1}\right),\\[4pt]
		G_1 &= \dfrac{1}{2M}\left(g_1 - g_2 \dfrac{\omega_1+\omega_2}{m_1+m_2}\right),\quad G_3 = \dfrac{1}{2M}\left(g_1 \dfrac{\omega_1-\omega_2}{m_1\omega_2+m_2\omega_1} - g_2 \dfrac{m_1-m_2}{m_1\omega_2+m_2\omega_1}\right),\\[4pt]
		G_2 &= \dfrac{1}{2M^2}\left(-g_1 \dfrac{m_1+m_2}{\omega_1+\omega_2} + g_2\right),\quad G_4 = \dfrac{1}{2M^2}\left(-g_1 \dfrac{m_1+m_2}{m_1\omega_2+m_2\omega_1} + g_2 \dfrac{\omega_1+\omega_2}{m_1\omega_2+m_2\omega_1}\right).
\end{aligned}
\end{equation}
As in the preceding text, $M$ is the mass of initial $1^+$ meson, \(m_1\) and \(m_2\) are the masses of the quark and antiquark in the meson, and \(\omega_1\) and \(\omega_2\) are the energies of the quark and antiquark.

For the \(0^-\) meson wave function, the independent radial wave functions are \(c_1\) and \(c_2\) \cite{Kim0-}; its positive-energy wave-function coefficients in Eq. (\ref{eq:0-++}) are expressed in terms of \(c_1\) and \(c_2\) as
\begin{equation}
	\label{eq:A2}
	\begin{aligned}
	C_1 &= \dfrac{1}{2}\left(c_1 + c_2 \dfrac{\omega_{f1}-\omega_{f2}}{m_{f1}-m_{f2}}\right),\quad C_3 = -\dfrac{M_f}{2}\left(c_1\dfrac{m_{f1}-m_{f2}}{m_{f1}\omega_{f2}+m_{f2}\omega_{f1}}+c_2\dfrac{\omega_{f1}-\omega_{f2}}{m_{f1}\omega_{f2}+m_{f2}\omega_{f1}}\right),\\[4pt]
	C_2 &= \dfrac{1}{2}\left(c_2 + c_1 \dfrac{m_{f1}-m_{f2}}{\omega_{f1}-\omega_{f2}}\right),\quad C_4 = \dfrac{M_f}{2}\left(c_1 + c_2 \dfrac{\omega_{f1}-\omega_{f2}}{m_{f1}-m_{f2}}\right)\dfrac{\omega_{f1}-\omega_{f2}}{m_{f1}\omega_{f2}+m_{f2}\omega_{f1}}.\\[4pt]
	\end{aligned}
\end{equation}
Here,  $M_f$ is the mass of final state $0^{-}$ meson, $m_{f1}$ and $m_{f2}$ are the masses of the quark and antiquark, and $\omega_{f1}$ and $\omega_{f2}$ are the energies of quark and antiquark in the meson.

The \(1^-\) meson wave function also has four independent radial wave functions, \(d_3\), \(d_4\), \(d_5\), and \(d_6\) \cite{Wang1-}. Its coefficients of positive-energy wave function in Eq. (\ref{eq:1-++}) are given by
\begin{flalign}
& D_1 = \frac{1}{2M_f(m_{f1}\omega_{f2}+m_{f2}\omega_{f1})}
\Bigl[
-(\omega_{f1}+\omega_{f2})\vec{q}_f{}^2 d_3
-(m_{f1}+m_{f2})\vec{q}_f{}^2 d_4
+2M_f^2\omega_{f2}d_5-2M_f^2 m_{f2}d_6
\Bigr], & \nonumber\\[4pt]
& D_2 = \frac{1}{2M_f(m_{f1}\omega_{f2}+m_{f2}\omega_{f1})}
\Bigl[
-(m_{f1}-m_{f2})\vec{q}_f{}^2 d_3
-(\omega_{f1}-\omega_{f2})\vec{q}_f{}^2 d_4
-2M_f^2 m_{f2}d_5+2M_f^2\omega_{f2}d_6
\Bigr], & \nonumber\\[4pt]
& D_3 = \frac12\Bigl[
d_3+\frac{m_{f1}+m_{f2}}{\omega_{f1}+\omega_{f2}}d_4
-\frac{2M_f^2}{m_{f1}\omega_{f2}+m_{f2}\omega_{f1}}d_6
\Bigr],
\quad D_5=\frac12\Bigl[
d_5-\frac{\omega_{f1}+\omega_{f2}}{m_{f1}+m_{f2}}d_6
\Bigr], & \nonumber\\[4pt]
& D_4 = \frac12\Bigl[
\frac{\omega_{f1}+\omega_{f2}}{m_{f1}+m_{f2}}d_3+d_4
-\frac{2M_f^2}{m_{f1}\omega_{f2}+m_{f2}\omega_{f1}}d_5
\Bigr],
\quad D_6=\frac12\Bigl[
-\frac{m_{f1}+m_{f2}}{\omega_{f1}+\omega_{f2}}d_5+d_6
\Bigr], & \nonumber\\[4pt]
& D_7 = \frac{M_f}{2}\frac{\omega_{f1}-\omega_{f2}}{m_{f1}\omega_{f2}+m_{f2}\omega_{f1}}
\Bigl[
d_5-\frac{\omega_{f1}+\omega_{f2}}{m_{f1}+m_{f2}}d_6
\Bigr], & \nonumber\\[4pt]
& D_8 = \frac{M_f}{2}\frac{m_{f1}+m_{f2}}{m_{f1}\omega_{f2}+m_{f2}\omega_{f1}}
\Bigl[
-d_5+\frac{\omega_{f1}+\omega_{f2}}{m_{f1}+m_{f2}}d_6
\Bigr]. & \label{eq:A3}
\end{flalign}
Here, $\vec{q}_f$ is the three-dimensional relative momentum inside the final $1^-$ meson.

\end{document}